\documentclass[final,5p,times,twocolumn,number]{elsarticle}
\usepackage{pdfpages}
\usepackage{amsmath,amssymb,graphicx,xcolor,booktabs}
\newsavebox{\fitbox}\newcommand{\fitcol}[1]{\sbox{\fitbox}{#1}\ifdim\wd\fitbox>\columnwidth\resizebox{\columnwidth}{!}{\usebox{\fitbox}}\else\usebox{\fitbox}\fi}
\usepackage[colorlinks=true,linkcolor=blue,citecolor=blue,urlcolor=blue]{hyperref}
\newcommand{\HeFour}{\ensuremath{{}^{4}\mathrm{He}}}
\newcommand{\tHp}{\ensuremath{p+{}^{3}\mathrm{H}}}
\newcommand{\tHen}{\ensuremath{n+{}^{3}\mathrm{He}}}
\newcommand{\MeV}{\ensuremath{\mathrm{MeV}}}
\newcommand{\keV}{\ensuremath{\mathrm{keV}}}

\newcommand{\EPole}{73.5\pm1.4}
\newcommand{\GPole}{89.4\pm2.2}

\journal{Physics Letters B}

\begin{document}
\begin{frontmatter}

\title{Coupled-channel four-nucleon scattering and the $0^+_2$
resonance of ${}^{4}\mathrm{He}$ from trapped spectra}

\author[huji]{Tafat Weiss Attia}
\author[huji]{Betzalel Bazak\corref{cor}}
\ead{betzalel.bazak@mail.huji.ac.il}
\cortext[cor]{Corresponding author}
\address[huji]{The Racah Institute of Physics,
The Hebrew University, Jerusalem 9190401, Israel}

\begin{abstract}
We determine the $J^\pi=0^+$ \tHp/\tHen\ scattering matrix below the
$d+d$ threshold from harmonically trapped four-nucleon spectra.
We use a finite-cutoff pionless effective field theory (EFT) Hamiltonian
constrained by two-nucleon $S$-wave scattering parameters and the binding
energies of ${}^3$H, ${}^3$He, and \HeFour.
The first excited state of \HeFour\ has a pole $74~\keV$ above the
\tHp\ threshold with a width of $89~\keV$, lower and narrower than
the empirical $S$-matrix pole at $114~\keV$ with a width of $392~\keV$. The proton-channel phase reaches
$90^\circ$ at $0.15~\MeV$, compared with $0.69~\MeV$ in the empirical
$R$-matrix analysis. The first two Coulomb-modified effective-range terms
include virtual coupling to the closed neutron channel and reproduce
the pole within the extraction uncertainties for this Hamiltonian.
In a sensitivity test with a fixed short-range matrix, raising the neutron
threshold by $29~\keV$ to its experimental value raises the pole energy
by $11~\keV$ and the width by $41~\keV$. At neutron laboratory energies
of $1$ and $2~\MeV$, the
neutron-channel phase agrees with the chiral N$^3$LO benchmarks within
about $2^\circ$. In the $0^+$ partial wave, charge exchange dominates at both energies, with a
probability rising from $84\%$ to $92\%$, about $5$--$9$ percentage
points below the benchmarks.
\end{abstract}

\end{frontmatter}

\section{Introduction}

The first excited state of \HeFour, the $0^+_2$ resonance, provides a
sensitive test of nuclear interactions and four-body continuum methods.
The resonance lies between the \tHp\ and \tHen\ thresholds, separated by
$0.76~\MeV$~\cite{Tilley1992}. In this interval, Coulomb repulsion and
coupling to the closed neutron channel shape the elastic amplitude.
The Mainz electron-scattering measurement of the $0^+_1\to0^+_2$
monopole transition form factor~\cite{Kegel2023} tested earlier
four-body predictions~\cite{Hiyama2004,Bacca2013} and provides a
benchmark for more recent calculations with pionless and chiral
interactions~\cite{Meissner2024,VivianiMonopole2024}.
Gamow shell-model calculations show that the form factor is sensitive
to the resonance energy~\cite{Michel2023}. The same resonance governs
the rapid rise of the elastic $0^+$ \tHp\ phase shift below the
\tHen\ threshold.

Even for a fixed interaction, four-body continuum methods give a spread
in the extracted resonance energies and widths~\cite{Duerinck2025}.
The empirical values also depend on how the resonance is defined.
In inelastic $\alpha$ scattering, for example, interference distorts
the observed peak and shifts its maximum away from the fitted
centroid~\cite{Cappuzzello2026}.
The $A=4$ evaluation of Tilley et al.~\cite{Tilley1992} gives a Breit--Wigner level
energy of approximately $0.40~\MeV$ above the \tHp\ threshold and a
width of $0.50~\MeV$, with a channel radius of $4.9~\mathrm{fm}$ in
both nucleon--trinucleon channels (their Table~4.3). Analytic
continuation of an $R$-matrix fit to scattering data places the
$S$-matrix pole at $E_R=0.114~\MeV$ with
$\Gamma=0.392~\MeV$~\cite{CsotoHale1997}.
Near the charged threshold, the energy dependence of the Coulomb
penetrability distorts the line shape, so a real-energy resonance
parameter can differ substantially from the real part of the pole.
A comparison of resonance energies alone is therefore ambiguous.
The energy dependence of the scattering matrix from the \tHp\
threshold across the \tHen\ threshold provides a more complete test.

Pionless EFT, in which pions are integrated
out and nucleons interact through contact
terms~\cite{BedaqueVanKolck2002,Hammer2020}, is well suited to this
test because its few-body predictions depend on very few parameters.
At leading order, two-nucleon $S$-wave data and the triton binding
energy determine the $\alpha$-particle binding energy through the
triton--$\alpha$ correlation~\cite{Platter2005,Bazak2019}.
The same few parameters fix other low-energy four-nucleon observables,
such as the singlet \tHen\ scattering length~\cite{Kirscher2010} and
low-energy few-nucleon scattering~\cite{SchaferBazak2023}.
In leading-order calculations, changing the regulator affects the
$0^+_2$ resonance and the singlet \tHp\ phase shift more strongly than
it affects the ground-state binding energy~\cite{KirscherGriesshammer2018}.
Calculations of charged-cluster scattering have reached
next-to-leading order with nonperturbative
Coulomb interactions~\cite{Rojik2026}, and a finite-cutoff
formulation, with regulator ranges chosen to reproduce the
two-nucleon effective ranges, gave the \tHp\ effective-range parameters
from trapped spectra~\cite{Avraham2025}.
The single-channel analysis stops at the \tHen\ threshold.
In this work, we use the same Hamiltonian to determine the coupled-channel scattering
matrix and test whether an interaction fixed by two-nucleon $S$-wave
data and the $A=3,4$ binding energies reproduces the $0^+_2$ resonance.

Direct four-body continuum calculations determine the scattering matrix by
matching the four-nucleon wave function to the asymptotic solutions in
each open channel~\cite{Viviani2017,Duerinck2025}. Harmonic confinement
offers another way to obtain the same information. In a single neutral
channel, the interaction shifts the discrete trap levels, and a
quantization condition relates each shifted energy to the free-space
phase shift~\cite{Busch1998,Stetcu2007,Luu2010}. When the scattering involves composite particles, the trap also acts on their constituents.
Varying its frequency allows finite-trap corrections to be separated
from the free-space amplitude~\cite{XilinZhang2020,ZhangPRL2020}.
Single-channel neutron--nucleus scattering provides a microscopic
benchmark for this approach~\cite{ZhangMicroscopic2024}.

For \tHp\ scattering, the asymptotic motion already includes Coulomb
repulsion, which changes the relation between a trapped energy and the
phase shift~\cite{ZhangCharged2024,Bagnarol2025}. Once the \tHen\ channel
opens, charge exchange couples the two channels and each level constrains
a combination of scattering amplitudes~\cite{GuoLong2022,ZhangCoupled2024}.
Zhang et al.~\cite{ZhangCoupled2024} treated both effects for this channel
pair using an effective two-cluster potential. Here the same four-nucleon Hamiltonian governs both the internal structure
of the clusters and their relative motion. The question is how accurately the resulting
four-nucleon levels determine each amplitude.

Between the \tHen\ and $d+d$ thresholds, the $0^+$ scattering matrix has
three independent real parameters: the two channel phase shifts and the
inelasticity. Interpolating several level trajectories to the same energy
at different trap frequencies supplies enough constraints to extract all
three. In practice, the phase-shift sum is better determined than the
difference or the inelasticity~\cite{Attia2026}. We therefore fit a real
symmetric short-range matrix $M(E,\omega)$ jointly to the spectra at all
frequencies. Its smooth energy dependence, motivated by multichannel
effective-range theory~\cite{RossShaw1961,LenskyBirse2011}, lets levels at
nearby energies constrain the same fit, while its explicit frequency
dependence accounts for finite-trap corrections. The free-space matrix
then gives the channel amplitudes and, by analytic continuation, the
$0^+_2$ pole. We test this extraction with synthetic spectra and with a
two-channel Gaussian cluster model whose continuum solution is computed
independently~\cite{Attia2026}. The two channels test the same Hamiltonian
through the proton resonance below the neutron threshold and charge exchange
above it.

\section{Hamiltonian and trapped spectra}

We use the finite-cutoff pionless Hamiltonian of
Ref.~\cite{Avraham2025}. For four nucleons in a harmonic
trap the Hamiltonian is given by
\begin{align}
H={}&T_{\rm int}
+\frac{m\omega^2}{2}\sum_i
(\mathbf r_i-\mathbf R_{\rm cm})^2
\nonumber\\
&+\sum_{i<j}\Bigl[
C_s\,\delta_{\Lambda_s}(r_{ij})\,\hat{\mathcal P}^{s}_{ij}
+C_t\,\delta_{\Lambda_t}(r_{ij})\,\hat{\mathcal P}^{t}_{ij}
+\frac{e_i e_j}{r_{ij}}
\Bigr]
\nonumber\\
&+D\sum_{i<j<k}\sum_{\rm cyc}
\delta_{\Lambda_3}(r_{ij})\,
\delta_{\Lambda_3}(r_{jk})\,
\hat{\mathcal P}^{1/2}_{ijk},
\label{eq:H}
\end{align}
where $T_{\rm int}$ is the internal kinetic energy,
$\mathbf R_{\rm cm}=\tfrac14\sum_i\mathbf r_i$ is the center-of-mass coordinate, and
$r_{ij}=|\mathbf r_i-\mathbf r_j|$.
The Gaussian regulator is
$\delta_\Lambda(r)=\exp(-\Lambda^2r^2/4)$.
The pair projectors $\hat{\mathcal P}^{s}_{ij}$ and
$\hat{\mathcal P}^{t}_{ij}$ select the spin-isospin channels
$(S,T)=(0,1)$ and $(1,0)$, respectively, while
$\hat{\mathcal P}^{1/2}_{ijk}$ projects three nucleons onto
$S=T=\tfrac12$.
The cyclic sum runs over the three cyclic permutations of
$(i,j,k)$, and $e_i=e$ for a proton and zero for a neutron.

As in Ref.~\cite{Avraham2025}, we use neutron--neutron-like singlet
inputs $a_s=-18.95~\mathrm{fm}$ and $r_s=2.75~\mathrm{fm}$ and the
neutron--proton triplet inputs $a_t=5.419~\mathrm{fm}$ and
$r_t=1.753~\mathrm{fm}$. The same singlet nuclear interaction is used
for all charge channels. These inputs fix the coupling strengths and
regulator cutoffs:
\begin{align*}
C_s&=-31.246~\MeV, & \Lambda_s&=1.115~\mathrm{fm}^{-1},\\
C_t&=-67.599~\MeV, & \Lambda_t&=1.296~\mathrm{fm}^{-1}.
\end{align*}
The three-body parameters,
$D=16.4~\MeV$ and $\Lambda_3=1.789~\mathrm{fm}^{-1}$, were fitted in
Ref.~\cite{Avraham2025} to the binding energies of ${}^3$H, ${}^3$He,
and \HeFour\ together.
We use equal nucleon masses,
$\hbar^2/m=41.471~\MeV\,\mathrm{fm}^2$, and
$e^2=1.44~\MeV\,\mathrm{fm}$, so the Coulomb interaction is the only source
of isospin breaking. The Hamiltonian omits the neutron--proton mass
difference and charge-dependent nuclear interactions.
These couplings fix the Hamiltonian for all subsequent scattering calculations.
The fit of two three-body parameters to three binding energies gives
$B({}^3\mathrm{H})=8.42~\MeV$,
$B({}^3\mathrm{He})=7.69~\MeV$, and
$B(\HeFour)=28.42~\MeV$, compared with the experimental values
$8.48$, $7.72$, and $28.30~\MeV$~\cite{AME2020}, respectively. The fit thus underbinds the triton by about $60~\keV$
and overbinds \HeFour\ by about $130~\keV$.
Within this Hamiltonian, Coulomb generates the threshold splitting
and admixes a small $T=3/2$ component into ${}^3\mathrm{He}$,
which is included throughout. The unrounded binding energies give
$\Delta(0)=B({}^3\mathrm{H})-B({}^3\mathrm{He})=0.735~\MeV$,
$4\%$ below the experimental value of $0.764~\MeV$~\cite{AME2020}.

\begin{figure}[t]
\centering
\includegraphics[width=\columnwidth]{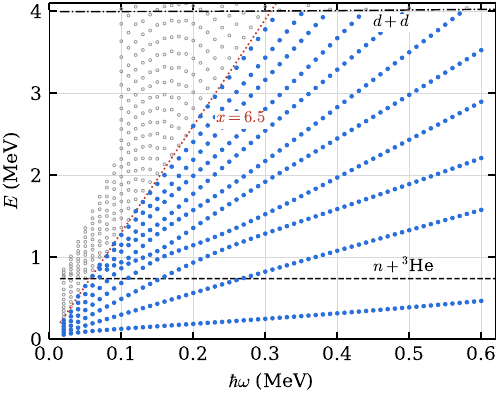}
\caption{
Trapped $0^+$ levels measured relative to the triton energy
at the same trap frequency,
$E=E_k(\omega)-E({}^3\mathrm{H};\omega)$.
Filled symbols denote the levels included in the fit,
$E\le4.0~\MeV$ and $x=E/(2\hbar\omega)\le6.5$;
open symbols denote the remaining levels.
The dashed curve marks the \tHen\ threshold, the dash-dotted
curve the $d+d$ threshold, and the dotted line the boundary $x=6.5$.
}
\label{fig:spectrum}
\end{figure}

We solve the $J^\pi=0^+$ problem using a basis of explicitly correlated
Gaussians optimized by the stochastic variational
method~\cite{VargaSuzuki1995,SuzukiVarga1998,Mitroy2013}.
The basis functions depend on all relative coordinates and cover
total-isospin sectors $T=0,1,2$, with approximately
$6300$--$10000$ functions per trap.
At each trap frequency we use one basis for all levels. We add
$300$--$940$ functions with $T=2$ to the best of several successively
enlarged bases, then refine the basis in up to four rounds. In the
final round, every fitted level shifts by at most $0.05~\keV$.
We compute the spectra at 59 frequencies,
$\hbar\omega=0.02$--$0.60~\MeV$ in steps of $0.01~\MeV$.
At each frequency we also compute the cluster energies and measure
each four-body level relative to the trapped triton energy,
$E=E_k(\omega)-E({}^3\mathrm{H};\omega)$.
Excluding the four-body ground state at each frequency, we select from
the 900 computed levels below the trapped $d+d$ threshold
(Fig.~\ref{fig:spectrum}) those satisfying $E\le4.0~\MeV$ and
$x=E/(2\hbar\omega)\le6.5$.

\section{Quantization condition and joint fit}
\label{sec:qc}

We label \tHp\ and \tHen\ as channels 1 and 2, respectively.
Their relative energies are $\varepsilon_1\equiv E$ and
$\varepsilon_2=E-\Delta(\omega)$, with
$\Delta(\omega)=E({}^3\mathrm{He};\omega)
-E({}^3\mathrm{H};\omega)$.
For equal nucleon masses, the channel momenta satisfy
\[
k_i^2=\frac{2\mu\varepsilon_i}{\hbar^2},\qquad
i=1,2,\qquad \mu=\tfrac34m .
\]
We define the Sommerfeld parameter
$\eta_S=k_C/k_1$, where
$k_C=\mu e^2/\hbar^2=1/a_B$, with $a_B\approx38.4~\mathrm{fm}$ the \tHp\ Bohr radius, and the Coulomb factor
$C^2=2\pi\eta_S/(e^{2\pi\eta_S}-1)$.

For two open channels, a real symmetric matrix $M$ determines
the Coulomb-referenced, flux-normalized reactance matrix $K$
and scattering matrix $S$ through
\begin{equation}
\begin{aligned}
K&=A^{1/2}(M-W)^{-1}A^{1/2},
& S&=(1+iK)(1-iK)^{-1},\\
A&=\mathrm{diag}(C^2k_1,\,k_2),
& W&=\mathrm{diag}\bigl(2k_C h(\eta_S),\,0\bigr),
\end{aligned}
\label{eq:K}
\end{equation}
where $h(\eta_S)=\left[\psi(1 + i\eta_S) + \psi(1-i\eta_S)\right] / 2-\ln\eta_S$ and
$\psi$ is the logarithmic derivative of the Gamma function.
The Coulomb-modified matrix $M$ separates the known long-range
Coulomb dependence from the short-range dynamics and admits an
effective-range expansion near threshold.
In the uncoupled limit, $M_{11}$ is the Coulomb-modified
effective-range function~\cite{RossShaw1961,LenskyBirse2011}.
The channel phase shifts and inelasticity are defined by
$S_{ii}=\eta e^{2i\delta_i}$.
The trapped levels satisfy the coupled-channel quantization condition
\begin{equation}
\det\left[M(E,\omega)-\mathcal{B}(E,\omega)\right]=0,
\qquad
\mathcal{B}=
\mathrm{diag}(\mathcal{B}_1,\mathcal{B}_2),
\label{eq:det}
\end{equation}
where $\mathcal{B}_1$ and $\mathcal{B}_2$ are the charged- and
neutral-channel trap functions, analogous to L\"uscher's
finite-volume function~\cite{Luscher1991}. They depend on the trap
and long-range interactions, independently of the short-range
nuclear potential.
For the charged channel,
\begin{equation}
\mathcal{B}_1(E,\omega)
=C^2k_1\cot\phi_1(E,\omega) +2k_Ch(\eta_S),
\label{eq:B1}
\end{equation}
where the decaying solution of the radial Schr\"odinger equation with
Coulomb and harmonic potentials defines the trap phase $\phi_1$.
Close to the origin, where the trap potential is negligible
($r\ll b$, with $b$ the oscillator length below),
this solution takes the form
\begin{equation}
u\propto\cos\phi_1F_0+\sin\phi_1G_0,
\end{equation}
with $F_0$ and $G_0$ the regular and irregular Coulomb functions.
We integrate the decaying solution inward and determine $\phi_1$ by
matching to $F_0$ and $G_0$ at a small radius,
$R=0.2~\mathrm{fm}$.
Varying the matching radius and integration parameters over the ranges
tested changes $\phi_1$ by less than $10^{-3}$ degrees
(Supplementary Sec.~S2).
For the neutral channel, the
analytic harmonic-trap result of Ref.~\cite{Busch1998} gives
\begin{equation}
\begin{gathered}
\mathcal B_2(E,\omega)=P/Q,\qquad b=\sqrt{\hbar/(\mu\omega)},\\
P=-\frac{2}{b}\,
\frac{1}{\Gamma(\tfrac14-\varepsilon_2/(2\hbar\omega))},
\quad
Q=\frac{1}{\Gamma(\tfrac34-\varepsilon_2/(2\hbar\omega))}.
\end{gathered}
\label{eq:B2}
\end{equation}
In practice we solve Eq.~\eqref{eq:det} multiplied by $Q\sin\phi_1$,
which removes the poles of the trap functions.
When $M_{12}=0$, Eq.~\eqref{eq:det} factorizes into the charged-channel
condition $\delta_1=\phi_1$ (mod $\pi$) and the neutral-channel
condition of Ref.~\cite{Busch1998}, $\mathcal B_2=M_{22}$.
We allow $M$ to depend on the trap frequency during the extraction.
Its free-space limit, $M(E,0)$, determines the physical scattering
matrix through Eq.~\eqref{eq:K}, with $\Delta(\omega)$ replaced
by $\Delta(0)$ in $k_2$.
Below the \tHen\ threshold, the second channel is closed, with $k_2=i\kappa_2$ and $\kappa_2=\sqrt{2\mu[\Delta(0)-E]}/\hbar$. Its free-space channel function is $-\kappa_2$, so the neutral diagonal
entry of the inverse-amplitude matrix is $M_{22}+\kappa_2$. Eliminating
that entry by a Schur complement gives
\begin{equation}
\begin{aligned}
C^2k_1\cot\delta_1+2k_Ch(\eta_S)&=X(E),\\
X(E)&=M_{11}(E,0)
-\frac{M_{12}^2(E,0)}{M_{22}(E,0)+\kappa_2}.
\end{aligned}
\end{equation}
Thus $X(E)$ is the Coulomb-modified effective-range
function~\cite{RossShaw1961,LenskyBirse2011}, including the
contribution of the closed \tHen\ channel.

We fit the trapped levels jointly using
\begin{equation}
M_{ij}(E,\omega)
=\sum_{r=0}^{n}a_{ij,r}T_r(z)
+(\hbar\omega)^2\sum_{r=0}^{m}c_{ij,r}T_r(z),
\label{eq:M}
\end{equation}
where $T_r$ are Chebyshev polynomials and $z$ maps the fitted
energy interval, from the lowest to the highest fitted level
($0.053$ and $3.971~\MeV$ in the nominal fit), linearly onto $[-1,1]$.
The $(\hbar\omega)^2$ term represents the leading finite-trap
correction~\cite{XilinZhang2020}; setting $\omega=0$ gives the
free-space matrix.

We fit the coefficients by comparing the roots of Eq.~\eqref{eq:det}
with the computed levels at each frequency. We first minimize the
residuals of Eq.~\eqref{eq:det}, linearized about each computed level,
using a soft-$L_1$ loss for the Newton residuals of the pole-free
quantization condition, from 64 random starting points.
We refine the best solution using the same loss, estimating the roots by
linear interpolation across sign changes on a $0.5~\keV$ energy grid.
Each unmatched predicted root incurs a $20~\keV$ residual penalty.
We use Brent's method to determine the final rms residual and to check
the level count in each trap. The nominal fit
($n=6$, $m=1$, 27 coefficients) reproduces the 500 levels with an rms deviation of
$0.042~\keV$ and gives the correct number of levels in every trap.
We chose the polynomial orders by cross-validation, withholding
entire traps; models of comparable quality enter the uncertainty
budget as a model-order variation (Supplementary Sec.~S3).
The multistart search can converge to local minima; we check both the
final rms residual and the level count in every trap.

As a complementary check, we apply the energy-by-energy
method of Ref.~\cite{Attia2026}.
For each target energy, we interpolate the trapped-level trajectories
to find the frequency at which each trajectory crosses that energy.
The resulting quantization conditions determine the three
independent elements of $M$ at the common energy, without
imposing a parametrization across energies.
This extraction neglects the explicit trap-frequency dependence
of $M$.
Comparing the two fits tests the combined effect of the assumed energy
dependence and the finite-trap corrections.

\section{Validation and uncertainties}
\label{sec:err}

We validate the extraction with synthetic spectra and an
independently solved two-channel cluster model~\cite{Attia2026}.
The synthetic tests assess sensitivity to the assumed energy
and trap-frequency dependence of $M$, while the cluster model
tests the charged-channel quantization condition and extraction
against an independent continuum calculation.
The deviations from the cluster model's continuum solution fall within
the bias estimates from the synthetic tests.

For each observable we combine in quadrature the uncertainty propagated
from the fit covariance,
changes under variations of the analysis and basis, and the
larger of the synthetic and cluster-model recovery errors.
For the resonance parameters, the synthetic bias estimates
dominate the uncertainty budget. A three-channel test finds only small
changes in the pole from the closed $d+d$ channel, but larger
phase-shift changes near the $d+d$ threshold, reaching $1.1^\circ$ at
$E=3.9~\MeV$. We include these shifts in the budget.
The tests, calibration procedure, and full budget are given
in Supplementary Secs.~S1--S6.

The quoted uncertainties estimate the extraction error for the chosen
Hamiltonian and numerical basis. They are not rigorous bounds or
confidence intervals and do not include EFT truncation errors.

\section{Results and discussion}

\subsection{Phase shifts and inelasticity}

\begin{figure*}[htbp]
\centering
\includegraphics[width=\textwidth]{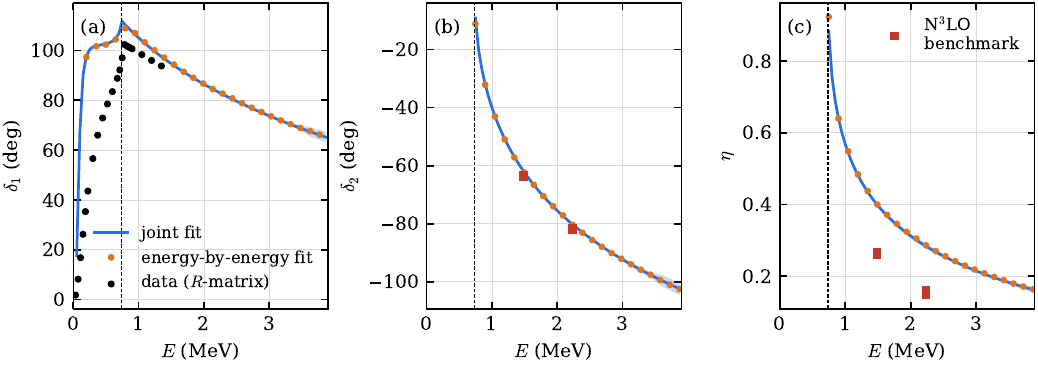}
\caption{
(a) \tHp\ phase shift $\delta_1$,
(b) \tHen\ phase shift $\delta_2$,
(c) inelasticity $\eta$, as functions of the energy above the
\tHp\ threshold.
Bands show the estimated extraction uncertainties of the
joint fit; orange points show the energy-by-energy extraction.
Black points are the $R$-matrix phase shift from Fig.~1 of Ref.~\cite{CsotoHale1997}.
Squares denote the N$^3$LO benchmark results
(AGS and HH)~\cite{Viviani2017} at neutron laboratory
energies $E_n=1$ and $2~\MeV$, placed at
$E=\Delta(0)+0.749\,E_n$.
The vertical dashed line marks the \tHen\ threshold.
}
\label{fig:phases}
\end{figure*}

Below the \tHen\ threshold, the \tHp\ phase shift reaches $90^\circ$
at $(0.150\pm0.004)~\MeV$ in our calculation and at about
$0.69~\MeV$ in the empirical $R$-matrix analysis~\cite{CsotoHale1997}
(Fig.~\ref{fig:phases}).
Calculations with chiral interactions also give a slower rise than the
present Hamiltonian~\cite{Duerinck2025}.
Above the \tHen\ threshold, where we follow the continuous branch of
$\delta_1=\tfrac12\arg S_{11}$, the empirical phase shift lies
$4$--$8^\circ$ below ours over the range of the $R$-matrix points.
Both differences exceed our estimated extraction uncertainties. The
empirical analysis quotes no uncertainties for these phase shifts.

The energy-by-energy extraction agrees with the joint fit at the
benchmark energies within $0.5^\circ$ in $\delta_1$, $0.3^\circ$ in
$\delta_2$, and $0.003$ in $\eta$.
Since both methods use the same trapped spectra, their agreement tests the
energy parametrization and finite-trap corrections in the joint fit.

\subsection{The $0^+_2$ resonance}

\begin{figure*}[t]
\centering
\includegraphics[width=\textwidth]{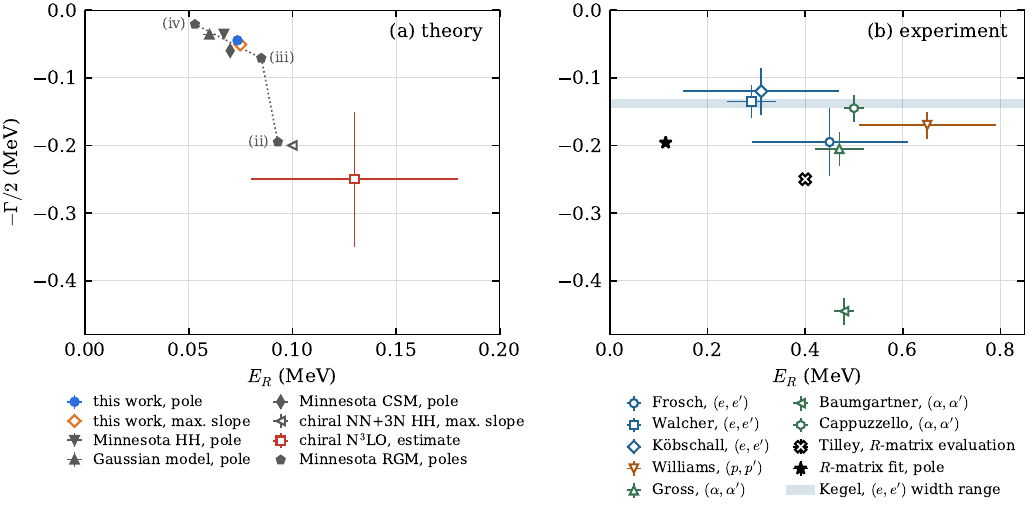}
\caption{
Selected resonance parameters of Table~\ref{tab:res} plotted as $(E_R,-\Gamma/2)$,
with $E_R$ above the \tHp\ threshold.
Filled symbols denote $S$-matrix poles and open symbols
other resonance prescriptions.
(a) Theory: the present results (pole and maximum slope,
the latter as an open diamond), the Minnesota HH
pole~\cite{Viviani2020}, the Gaussian-model pole obtained
by Coulomb continuation~\cite{GattobigioKievsky2023},
the Minnesota complex-scaling pole~\cite{Aoyama2016},
the chiral NN+3N maximum-slope values~\cite{VivianiMonopole2024},
the N$^3$LO estimate~\cite{Duerinck2025}, and the poles of the
Minnesota-based RGM calculation~\cite{CsotoHale1997};
the dotted line connects its three model spaces.
(b) Parameters extracted from scattering data. Baumgartner et al.\
give the $R$-matrix level energy and width fitted to their
$(\alpha,\alpha')$ spectrum~\cite{Baumgartner1981}, and the open cross
the $R$-matrix evaluation of Tilley et al.~\cite{Tilley1992}. The other open
symbols give line-shape parameters, and the filled star marks the
empirical $S$-matrix pole~\cite{CsotoHale1997}.
The band shows the range of central widths from the four Mainz
fits~\cite{Kegel2023}, which give no centroid.
Note the different $E_R$ scales of the two panels.
}
\label{fig:resonance}
\end{figure*}

We locate the resonance by analytically continuing
$M(E,0)$ from the joint fit to complex energy.
The $S$-matrix pole satisfies
\begin{equation}
\begin{gathered}
\det\!\left[
M(E,0)-
\begin{pmatrix}
2k_C\mathcal H(\eta_S)&0\\
0&-\kappa_2
\end{pmatrix}
\right]=0,
\\
\mathcal H(\eta)=\psi(i\eta)+\frac{1}{2i\eta}-\ln(i\eta),
\end{gathered}
\label{eq:pole}
\end{equation}
on the sheet with $\mathrm{Im}\,k_1<0$ and
$\mathrm{Re}\,\kappa_2>0$, corresponding to the unphysical
\tHp\ sheet and the closed \tHen\ channel.
On the positive real energy axis,
$2k_C\mathcal H(\eta_S)=2k_Ch(\eta_S)+iC^2k_1$.
Writing the pole energy as $E_{\rm pole}=E_R-i\Gamma/2$,
we obtain $E_R=\EPole~\keV$ and
$\Gamma=\GPole~\keV$
(Table~\ref{tab:res} and Fig.~\ref{fig:resonance}). These are extraction
uncertainties for the specified Hamiltonian. Excluding traps with
$\hbar\omega<0.1~\MeV$ changes both pole parameters by at most about
$0.1~\keV$ (Supplementary Secs.~S1 and S3).
The maximum-slope prescription,
$\Gamma_{\rm slope}=2/(d\delta_1/dE)$ evaluated at the maximum
of $d\delta_1/dE$ below the \tHen\ threshold, with $\delta_1$ in
radians~\cite{Duerinck2025}, gives an energy consistent with
$E_R$ but a width approximately $12~\keV$ larger.
This difference exceeds the quoted extraction uncertainties
and illustrates the distinction between the two resonance
definitions near a charged threshold.

Near the \tHp\ threshold, the elastic function $X(E)$ admits the
Coulomb-modified effective-range expansion
\[
X(E)=-\frac{1}{a_C}+\frac12r_Ck_1^2+\cdots.
\]
Extrapolating $X(E)$ to threshold gives $a_C=-41.9(23)~\mathrm{fm}$.
A three-term effective-range fit below $0.2~\MeV$ gives
$r_C=2.9(9)~\mathrm{fm}$ (Supplementary Sec.~S7).
The earlier single-channel calculation with the same Hamiltonian gave
$r_{pt}^{0,0}=2.9(2)~\mathrm{fm}$ and $a_{pt}^{0,0}=-31(2)~\mathrm{fm}$
in the $S=0$, $I=0$ sector~\cite{Avraham2025}.
The effective ranges agree, while the scattering length in the physical
\tHp\ channel is $10.9~\mathrm{fm}$ more negative.
The two calculations describe different channel projections and do not
constitute a direct comparison of extraction methods. The isospin-projected
single-channel calculation does not explicitly resolve the two physical
charge channels with their distinct thresholds and associated isospin
mixing. The present elastic function explicitly includes virtual coupling
to the closed neutron channel.
Our scattering length is also more negative than the values
$-15.5$ to $-37.4~\mathrm{fm}$ reported for the realistic
interactions considered in Table~II of Ref.~\cite{Lazauskas2009},
as expected for a lower pole.
Retaining only the scattering-length and effective-range terms of the
three-term fit to $X(E)$ places the pole at $E_R=73.2~\keV$ with
$\Gamma=90.5~\keV$, within $0.3$ and $1.1~\keV$ of the full result
(Supplementary Sec.~S7).
These two terms already contain the virtual contribution of the
closed \tHen\ channel through $X(E)$, so the large negative $a_C$ is
the threshold signature of this low-lying state.
The lower pole energy implies stronger Coulomb suppression:
$C^2=0.14$ at our $E_R$, compared with $0.22$ at the empirical pole
energy. The real-axis factor $C^2k_1$ differs by about a factor of two,
whereas the pole widths differ by a factor of about four. The width also
depends on the energy dependence of the elastic effective-range function
and the Coulomb channel function. A quantitative separation of these
effects requires further information about the empirical amplitude.

\begin{table*}[t]
\centering
\caption{
Resonance energy $E_R$ above the \tHp\ threshold and width
$\Gamma$ of the $0^+_2$ state, in keV.
``Pole'' denotes an $S$-matrix pole at $E_R-i\Gamma/2$.
For ``slope,'' $E_R$ is the energy at which $d\delta_1/dE$ is largest
and $\Gamma=2/(d\delta_1/dE)$ there, with $\delta_1$ in radians.
Parentheses give uncertainties in the last quoted digits. For this
work they give estimated extraction uncertainties dominated by synthetic-model
bias.
No uncertainties are given in Ref.~\cite{CsotoHale1997}.
For the historical scattering measurements we give the resonance parameters
compiled in Fig.~1 of Ref.~\cite{Cappuzzello2026}, rounded to $10~\keV$
with $E_R=E_x-19.813~\MeV$. The Mainz width range spans the central values
from four line-shape and background fits~\cite{Kegel2023}.
The Minnesota-based RGM results use an added tensor force
in the model spaces (ii)--(iv) of Cs\'ot\'o and Hale~\cite{CsotoHale1997}:
(ii) is the authors' preferred space, while (iii) and (iv)
include $d+d$ configurations and overbind.
}
\label{tab:res}
\begin{tabular}{llcc}
\toprule
 & & $E_R$ & $\Gamma$\\
\midrule
This work
 & pole & $73.5(14)$ & $89.4(22)$\\
 & slope & $74.9(13)$ & $101.7(29)$\\
 & $\delta_1=90^\circ$ & $149.7(38)$ & --\\
\midrule
Minnesota potential, HH~\cite{Viviani2020}
 & pole & 67 & 70\\
 & slope & 64 & 88\\
Minnesota potential, CSM~\cite{Aoyama2016}
 & pole, complex scaling & $\sim70$ & $\sim120$\\
Minnesota-based RGM~\cite{CsotoHale1997}: (ii)
 & pole & 93 & 390\\
\quad (iii), with $d+d$, $L=S=0$
 & pole & 85 & 142\\
\quad (iv), with $d+d$, $L=S=0,2$
 & pole & 53 & 42\\
Gaussian model~\cite{GattobigioKievsky2023}
 & pole, Coulomb continuation & $60(3)$ & $72(12)$\\
 & pole, four-body force released & $68(1)$ & $14(10)$\\
Chiral NN+3N, HH~\cite{VivianiMonopole2024}
 & slope & $\sim100$ & $\sim400$\\
Chiral N$^3$LO~\cite{Duerinck2025}
 & estimate (slope and pole) & $130(50)$ & $500(200)$\\
\midrule
Frosch et al.~\cite{Frosch1968} & $(e,e')$ spectrum & $450(160)$ & $390(100)$\\
Walcher~\cite{Walcher1970} & $(e,e')$ spectrum & $290(50)$ & $270(50)$\\
K\"obschall et al.~\cite{Kobschall1983} & $(e,e')$ spectrum & $310(160)$ & $240(70)$\\
Kegel et al.~\cite{Kegel2023} & $(e,e')$ width & -- & $262$--$288$\\
Williams~\cite{Williams1966} & $(p,p')$ spectrum & $650(140)$ & $340(40)$\\
Gross et al.~\cite{Gross1969} & $(\alpha,\alpha')$ spectrum & $470(50)$ & $410(50)$\\
Baumgartner et al.~\cite{Baumgartner1981} & $(\alpha,\alpha')$, $R$-matrix level & $480(20)$ & $890(40)$\\
Data, $\alpha$ scattering~\cite{Cappuzzello2026}
 & Fano line shape & $500(20)$ & $290(40)$\\
Tilley et al.~\cite{Tilley1992} & $R$-matrix evaluation & $\sim400$ & 500\\
Data, $R$-matrix fit~\cite{CsotoHale1997}
 & pole & 114 & 392\\
\bottomrule
\end{tabular}
\end{table*}

\subsection{Comparison with other Hamiltonians}

Fits to measured inelastic electron-, proton-, and $\alpha$-scattering
spectra give centroid energies from $290$ to $650~\keV$ above the
\tHp\ threshold (Table~\ref{tab:res}). By comparison, analytic
continuation of the $R$-matrix fit to scattering data gives a pole
energy of $114~\keV$~\cite{CsotoHale1997}.
The Fano fit to the $\alpha$-scattering spectrum gives a width of
$(290\pm40)~\keV$~\cite{Cappuzzello2026}, consistent with the
$262$--$288~\keV$ central values from four fits to the Mainz
electron-scattering data~\cite{Kegel2023}.

The Minnesota HH and complex-scaling calculations, the Gaussian model
with Coulomb continuation, and the present Hamiltonian give central values of
$E_R=60$--$74~\keV$ and $\Gamma=70$--$120~\keV$, against
$114$ and $392~\keV$ for the empirical pole (Table~\ref{tab:res}
and Fig.~\ref{fig:resonance}). The numerical uncertainty of the Minnesota
complex-scaling result is several tens of keV~\cite{Aoyama2016}.
The quoted energy and width ranges of
the chiral N$^3$LO estimate~\cite{Duerinck2025} each include the
corresponding empirical pole value.
Across seven chiral interactions, the HH maximum-slope energies span
$118$--$134~\keV$, while the widths span $400$--$989~\keV$~\cite{Viviani2020};
the later HH calculation of Ref.~\cite{VivianiMonopole2024}, listed in
Table~\ref{tab:res}, gives about $100$ and $400~\keV$.
The calculations in Table~\ref{tab:res} use their respective neutron
thresholds. The variation below quantifies the sensitivity to that
threshold for the present Hamiltonian.

The Minnesota-based RGM calculations illustrate the sensitivity of the
pole to the model space at fixed interaction~\cite{CsotoHale1997}.
Adding $d+d$ configurations with $L=S=0$ reduces the width from
$390$ to $142~\keV$. Including the tensor-coupled $L=S=2$
configurations reduces it further to $42~\keV$. Across the three
spaces, $E_R$ falls from $93$ to $53~\keV$ and the near-threshold
phase shift rises more rapidly.
In the present calculation the central interaction conserves orbital
angular momentum and spin separately. The $L=S=0$ sector therefore
decouples from $L=S=2$.
Tensor mixing is beyond the central $S$-wave interaction used here.
The RGM sequence tests the model space of a different Hamiltonian and
therefore cannot quantify the EFT truncation error of the present result.

Our threshold splitting is $29~\keV$ below the experimental one,
reflecting the differential binding-energy error of the two trinucleons
in a Hamiltonian with Coulomb as its only source of isospin breaking.
As a sensitivity test, we hold the fitted $M(E,0)$ fixed and raise the
neutron threshold in $\kappa_2$ from $0.73514$ to $0.7638~\MeV$.
The pole energy rises by $11.1~\keV$ to $84.6~\keV$, and the width
increases by $40.8~\keV$ to $130.2~\keV$. Both shifts exceed the
extraction uncertainties. At fixed $M(E,0)$, the threshold shift alone
would close only $27\%$ of the energy gap to the empirical pole and
$13\%$ of the width gap.
The energy at which $\delta_1=90^\circ$ rises from $0.150$ to
$0.245~\MeV$, compared with about $0.69~\MeV$ in the empirical analysis.
The sensitivity arises from partial cancellation between $M_{22}$ and
$\kappa_2$ in the elastic effective-range function
(Supplementary Sec.~S8). Changing the Hamiltonian to reproduce the
experimental splitting would also change $M(E,0)$. That change could
reinforce or compensate the explicit threshold effect; its sign and
magnitude cannot be inferred from the fixed-$M$ test.

Earlier pionless EFT calculations found substantial regulator sensitivity
of the $0^+_2$ resonance~\cite{KirscherGriesshammer2018}. Near-threshold
pole parameters can be particularly sensitive to interaction corrections
because of cancellations in the inverse amplitude and coupling to nearby
thresholds. A quantitative EFT truncation estimate would require an
order-by-order analysis, complemented by systematic regulator variations;
we do not undertake such an analysis here.

\subsection{Above the \tHen\ threshold}

We compare our results with the N$^3$LO benchmark calculations of
Ref.~\cite{Viviani2017}, which are distinct from the resonance
estimate of Ref.~\cite{Duerinck2025}, at the same neutron-channel
relative kinetic energies,
$E=\Delta(0)+0.749\,E_n$. These benchmarks use a chiral two-nucleon
interaction without an additional three-nucleon force.
Between $E_n=1$ and $2~\MeV$, the \tHen\ phase decreases by
$18.3^\circ$, compared with $18.0^\circ$ (AGS) and $18.2^\circ$ (HH).
The phases agree within about $2^\circ$ at both energies
(Table~\ref{tab:lit}). In the $0^+$ partial wave, charge exchange dominates in all three calculations:
$1-\eta^2$ rises from $84\%$ to $92\%$ for this Hamiltonian and from
about $93\%$ to $97$--$98\%$ in the benchmarks. At $2~\MeV$, this leaves
$8.0\%$ of the incident $0^+$ neutron-channel flux in the elastic channel,
compared with $2.2$--$2.6\%$ in the benchmarks. The difference exceeds
both the extraction uncertainty and the spread between benchmark methods.

The tested extraction effects are small compared with the difference
of about $0.13$ in $\eta$.
A closed $d+d$ channel, to which the $0^+$ channel couples in other
calculations~\cite{DeltuvaFonseca2007,Aoyama2012}, changes $\eta$ by
at most $0.002$ below $3~\MeV$ when included explicitly in the fit
(Supplementary Sec.~S6), and the synthetic tests of the assumed
energy dependence give at most $0.006$.
The differences in charge exchange may reflect several differences
between the Hamiltonians; they cannot be attributed uniquely to any
particular interaction component.

At the neutron-channel threshold, $E=\Delta(0)$ and
$k_2\to0$, the complex scattering length satisfies
\[
-\frac{1}{a_2}
=M_{22}
-\frac{M_{12}^2}
{M_{11}-2k_C\mathcal H(\eta_S)},
\]
with all matrix elements evaluated at
$(E,\omega)=(\Delta(0),0)$.
We obtain $a_2=7.61(13)-3.00(7)\,i~\mathrm{fm}$.
Its real part lies $0.15$--$0.24~\mathrm{fm}$ above the empirical central
values (Table~\ref{tab:lit}) and is consistent with AV18+UIX within the quoted uncertainties. The magnitude of its imaginary part is about
one-third smaller than inferred from thermal absorption, consistent
with weaker charge exchange relative to the two chiral benchmarks.
This comparison is interaction dependent: AV18+UIX+$V_3^*$ in
Table~\ref{tab:lit} gives an imaginary part closer to ours than to the
empirical value. The variation among the AV18-based Hamiltonians
illustrates the sensitivity of threshold absorption to three-nucleon
interactions.

\begin{table*}[t]
\centering
\caption{
Comparison of the $0^+$ \tHen\ phase shift $\delta_2$
(in degrees), inelasticity $\eta$, charge-exchange probability
$1-\eta^2$, and singlet scattering length $a_2$ (in fm).
The scattering observables are evaluated at the relative
kinetic energies corresponding to neutron laboratory energies
$E_n=1$ and $2~\MeV$ in the benchmark:
$E-\Delta(0)=0.749\,E_n$.
For our equal-mass Hamiltonian, the laboratory-to-relative-energy
conversion gives $E-\Delta(0)=\tfrac34E_n$. This raises the two
comparison energies by $1$ and $2~\keV$, respectively, and changes
the calculated $\delta_2$ by less than $0.04^\circ$ in each case.
The benchmark uses the chiral N$^3$LO two-nucleon interaction
and the AGS and HH methods~\cite{Viviani2017}.
The empirical real singlet scattering lengths are
$7.370(58)$, compiled in Ref.~\cite{HofmannHale2003}
using the spin-dependent result of Ref.~\cite{Zimmer2002},
and $7.456(20)$ from Ref.~\cite{Huffman2004}
(see also Ref.~\cite{Huber2014}).
The imaginary part is inferred from thermal absorption
measurements~\cite{AlsNielsen1964}; the numerical value is taken
from Table II of Ref.~\cite{HofmannHale2003}.
The AV18 results, with and without additional three-nucleon
forces, are also from Ref.~\cite{HofmannHale2003}; their parentheses
indicate estimated finite-energy extraction uncertainties.
}
\label{tab:lit}
\begin{tabular}{lccc}
\toprule
 & This work & AGS & HH\\
\midrule
$\delta_2(E_n=1~\MeV)$
 & $-61.9(3)$ & $-63.4$ & $-64.0$\\
$\delta_2(E_n=2~\MeV)$
 & $-80.2(3)$ & $-81.4$ & $-82.2$\\
$\eta(E_n=1~\MeV)$
 & $0.400(5)$ & $0.267$ & $0.259$\\
$\eta(E_n=2~\MeV)$
 & $0.284(6)$ & $0.162$ & $0.147$\\
$1-\eta^2(E_n=1~\MeV)$
 & $0.840(4)$ & $0.929$ & $0.933$\\
$1-\eta^2(E_n=2~\MeV)$
 & $0.920(3)$ & $0.974$ & $0.978$\\
\midrule
$a_2$, this work
 & \multicolumn{3}{l}{$7.61(13)-3.00(7)\,i$}\\
Empirical $\mathrm{Re}\,a_2$
 & \multicolumn{3}{l}{
 $7.370(58)$~\cite{HofmannHale2003},
 $7.456(20)$~\cite{Huffman2004}}\\
Empirical $\mathrm{Im}\,a_2$
 & \multicolumn{3}{l}{$-4.448(5)$~\cite{HofmannHale2003}}\\
AV18
 & \multicolumn{3}{l}{$7.81(2)-4.96(2)\,i$}\\
AV18+UIX
 & \multicolumn{3}{l}{$7.62(1)-4.07(3)\,i$}\\
AV18+UIX+$V_3^*$
 & \multicolumn{3}{l}{$7.57(5)-3.42(1)\,i$}\\
\bottomrule
\end{tabular}
\end{table*}

\section{Conclusions}

A finite-cutoff pionless EFT Hamiltonian constrained by two-nucleon
$S$-wave data and the binding energies of ${}^3$H, ${}^3$He, and \HeFour\ places the
$0^+_2$ resonance $74~\keV$ above the \tHp\ threshold, with a width
of $89~\keV$.
Our \tHp\ phase reaches $90^\circ$ at $0.15~\MeV$, compared with
about $0.69~\MeV$ in the empirical analysis, whose pole lies at
$114~\keV$ with a width of $392~\keV$. The discrepancy in the
near-threshold proton amplitude is thus visible on the real energy axis
as well as at the pole. The Coulomb-modified scattering length and
effective range reproduce the calculated pole within the extraction
uncertainties. Both parameters already include virtual coupling to
the closed neutron channel. At fixed $M(E,0)$, raising the neutron
threshold by $29~\keV$ to its experimental value would close about a
quarter of the gap in the pole energy and an eighth of the gap in the
width.

Above the neutron threshold, the same Hamiltonian reproduces the
$18^\circ$ decrease of the neutron-channel phase between neutron
laboratory energies of $1$ and $2~\MeV$ in the chiral benchmarks.
In the $0^+$ partial wave, charge exchange dominates at both energies,
although the transfer
probability is $5$--$9$ percentage points below the benchmarks.
The smaller magnitude of the imaginary neutron scattering length
shows weaker charge exchange also in the comparison with threshold data.

A joint fit of a reduced two-channel matrix to
500 trapped levels determines the full coupled-channel scattering
matrix, including the phase-shift difference and inelasticity, which
are less precisely determined in an energy-by-energy extraction~\cite{Attia2026}.
Synthetic spectra and an independently solved cluster model test
the extraction. The estimated extraction uncertainties are $1.4~\keV$ for the pole
energy and $2.2~\keV$ for the width. These uncertainties characterize the extraction for the
chosen Hamiltonian and numerical basis. The EFT truncation uncertainty
remains to be estimated. The discrepancies with empirical scattering
are much larger than the tested extraction effects.

The same trapped states could be used to study the monopole response.
Comparison with electron scattering would require transition charge
matrix elements and a prescription for extracting the resonance
strength from the continuum response.

\section*{Supplementary material}
Supplementary material associated with this article is available in the online version.

\section*{Acknowledgements}
We thank Nir Barnea for a careful reading of the manuscript and
valuable comments.
This work was supported by the Israel Science Foundation (ISF), Grant No.~2441/24.


\clearpage


\section*{Supplementary material}

# Supplementary Material

Coupled-channel four-nucleon scattering and the $0_2^+$ resonance of $^4$He from trapped spectra


Tafat Weiss Attia and Betzalel Bazak

The Racah Institute of Physics, The Hebrew University, Jerusalem 9190401, Israel


## S1. Validation and uncertainty budget

The nominal $(n, m) = (6, 1)$ fit uses 500 levels from 59 traps with $E \leq 4.0$ MeV and $x = E/(2\hbar\omega) \leq 6.5$. The rms residual (quantization-condition root minus computed level) is 0.0416 keV. Fitting the threshold splittings to $d_0 + d_2(\hbar\omega)^2 + d_4(\hbar\omega)^4$ gives $\Delta(0) = d_0 = 0.735140$ MeV.

For each observable $O$, we combine the extraction uncertainties in quadrature,

$$\sigma_{\text{ext}}^2(O) = \sigma_{\text{cov}}^2(O) + \sum_g \Delta_g^2(O) + \max\{b_{\text{syn}}(O), b_{\text{cl}}(O)\}^2.$$

Here $\Delta_g$ is the largest absolute shift in variation group $g$ (Table S1). We propagate $C = s^2(J^T J)^{-1}$ by central differences along its eigenvectors, where $J$ is the Jacobian of the unweighted level residuals and $s^2$ their variance. We locate the maximum of $d\delta_1/dE$ below the neutron threshold by continuous search. The last term uses the larger recovery error from the synthetic spectra (Sec. S4) and the cluster model (Sec. S5). For the phases and inelasticity, we take the largest absolute synthetic bias within 0.3 MeV of each energy, restricting the search to the observable's domain. These estimates are neither rigorous bounds nor confidence intervals and exclude EFT truncation errors.

The basis includes $T = 0, 1, 2$ for four nucleons and $T = 1/2, 3/2$ for $^3$He; these exhaust the possible total isospins for the respective systems. Relative to the calculation with four-body isospin $T \leq 1$, these additions shift $\delta_2$ by at most $0.3^\circ$ and $\eta$ by at most 0.001 over 0.8–3 MeV.

Table S1: Analysis variations and uncertainty budget. The first row gives the nominal values. Subsequent rows give absolute shifts or contributions to the extraction uncertainty. Totals are evaluated before rounding the individual contributions. Resonance parameters are in keV; $\eta$ is evaluated at $E = \Delta(0) + 0.749E_n$. The closed-$d + d$ resonance entries come from continuation of the three-channel matrix (Sec. S6).

| | $0_2^+$ (keV) | | | | $\eta$ | |
|---|---|---|---|---|---|---|
| variation | $E_{\text{pole}}$ | $\Gamma_{\text{pole}}$ | $E_{\text{slope}}$ | $\Gamma_{\text{slope}}$ | $E_n = 1$ | $E_n = 2$ MeV |
| nominal | 73.5 | 89.4 | 74.9 | 101.7 | 0.400 | 0.284 |
| frequency window ($\hbar\omega \leq 0.45, \leq 0.50, \geq 0.1$) | $< 0.1$ | 0.1 | $< 0.1$ | 0.1 | $< 0.001$ | $< 0.001$ |
| $(\hbar\omega)^4$ term | $< 0.1$ | $< 0.1$ | $< 0.1$ | $< 0.1$ | $< 0.001$ | $< 0.001$ |
| $x$ cut ($x \leq 5.5$, $\leq 6.0$) | $< 0.1$ | $< 0.1$ | $< 0.1$ | $< 0.1$ | $< 0.001$ | $< 0.001$ |
| fitted energy range ($E \leq 3.2$, $\leq 3.5$ MeV) | $< 0.1$ | $< 0.1$ | $< 0.1$ | $< 0.1$ | $< 0.001$ | $< 0.001$ |
| model order ($n = 4$–$7$, $m \leq 2$, CV within 20%) | 0.2 | 0.1 | 0.2 | 0.1 | $< 0.001$ | 0.001 |
| basis enlargement (last step repeated) | $< 0.1$ | $< 0.1$ | $< 0.1$ | $< 0.1$ | $< 0.001$ | $< 0.001$ |
| closed $d + d$ channel | 0.1 | 0.1 | $< 0.1$ | 0.1 | $< 0.001$ | $< 0.001$ |
| statistical (full covariance) | $< 0.1$ | $< 0.1$ | $< 0.1$ | $< 0.1$ | $< 0.001$ | $< 0.001$ |
| variants above, in quadrature | 0.2 | 0.1 | 0.2 | 0.1 | 0.001 | 0.001 |
| synthetic floor (out-of-family truths) | 1.4 | 2.2 | 1.3 | 2.9 | 0.005 | 0.006 |
| cluster-model recovery (exact) | $< 0.1$ | 0.6 | $< 0.1$ | 0.2 | 0.001 | 0.001 |
| **total (quoted)** | 1.4 | 2.2 | 1.3 | 2.9 | 0.005 | 0.006 |

## S2. Charged-channel trap phase

We integrate the decaying radial solution for the harmonic-oscillator and point-Coulomb potentials inward with the adaptive eighth-order Dormand–Prince Runge–Kutta method (DOP853) at relative tolerance $10^{-11}$. The starting radius is $r_0 = r_{\mathrm{tp}} + 8b$, where $r_{\mathrm{tp}} = b\sqrt{2E/(\hbar\omega)}$ is the oscillator turning point and $b = \sqrt{\hbar/(\mu\omega)}$. At this radius we impose the leading WKB boundary condition for the decaying solution,

$$\frac{u'(r_0)}{u(r_0)} = -\sqrt{q(r_0)}, \qquad q(r) = \frac{2\mu}{\hbar^2}\left(\frac{e^2}{r} + \frac{\mu\omega^2 r^2}{2} - E\right).$$

At $R = 0.2$ fm, matching gives $\tan\phi_1 = (LF_0 - F_0')/(G_0' - LG_0)$, with $L = u'/u$ and radial derivatives denoted by primes. Starting at $r_{\mathrm{tp}} + 12b$ or $r_{\mathrm{tp}} + 16b$, matching at 0.1 or 0.4 fm, and varying the tolerance from $10^{-9}$ to $10^{-13}$ changes $\phi_1$ by less than $10^{-3}$ degrees. On 27 test points spanning $x = 0.6$–$15$ and $\hbar\omega = 0.02$–$0.6$ MeV, the zero-charge limit reproduces the Busch function [1] to $4 \times 10^{-5}$ degrees. At the full set of fitted energies the maximum deviation reaches $1.1 \times 10^{-4}$ degrees (at $\hbar\omega = 0.6$ MeV); reducing the matching radius to 0.1 fm lowers it to $1.4 \times 10^{-5}$.

For each frequency, we unwrap $\phi_1$, tabulate it on an $x$ grid with spacing 0.01, and interpolate with cubic splines. Checks at each fitted energy and at offsets of $\pm 0.2$ keV give agreement with direct evaluation to $10^{-7}$ degrees; the QC roots move by less than $10^{-6}$ keV.

## S3. Fit diagnostics

We withhold entire traps in cross-validation. Orders $n = 5$–$7$, $m = 1, 2$ give rms errors of 0.042–0.044 keV. The nominal fit gives 0.0425 keV, compared with a minimum of 0.0419 keV. We include all models within 20% of this minimum in the model-order variation.

Residuals are defined as the converged quantization-condition root minus the computed level energy. The largest residuals reach 0.3 keV in the weakest traps ($\hbar\omega < 0.1$ MeV). Below $\hbar\omega = 0.05$ MeV the mean residual is $-0.12$ keV and the rms is 0.14 keV. In the 0.05–0.1 MeV band these become $-0.05$ and 0.085 keV, respectively. The rms is 0.02 keV in each higher-frequency band (Fig. S1). The final basis enlargement shifts levels by 0.02 keV rms overall and 0.01 keV below $\hbar\omega = 0.05$ MeV. These shifts are too small to account for the weak-trap residuals. We repeat the final enlargement to estimate the basis contribution in Table S1. The negative residuals are consistent with a remaining variational overestimate of the four-body energies, possibly associated with the description of extended wave functions in wide traps. However, the fitted QC roots are not independent exact eigenvalues, and the energies are measured relative to the variational triton energy. The residuals therefore do not establish the origin or magnitude of the remaining basis error. Across the frequency windows tested, the pole energy and width each shift by at most about 0.1 keV (Table S1).

Excluding $\hbar\omega < 0.1$ MeV gives a prediction error of 0.12 keV rms for the 58 withheld levels. Training only on $\hbar\omega \leq 0.45$ MeV gives 0.10 keV for the 91 stronger-trap levels. Across frequency windows, the free-space phases shift by at most $0.4^\circ$ and $\eta$ by 0.004 from the neutron threshold to 3.9 MeV.

## S4. Synthetic stress tests and uncertainty calibration

We generate synthetic levels on the production trap grid with $\Omega = \hbar\omega$ in MeV and

$$M_{ij}^0(E, \Omega) = \sum_{r=0}^{3} a_{ij,r} T_r(z) + \Omega^2 \sum_{r=0}^{1} c_{ij,r} T_r(z), \qquad z = \frac{2(E - E_{\mathrm{lo}})}{E_{\mathrm{hi}} - E_{\mathrm{lo}}} - 1,$$

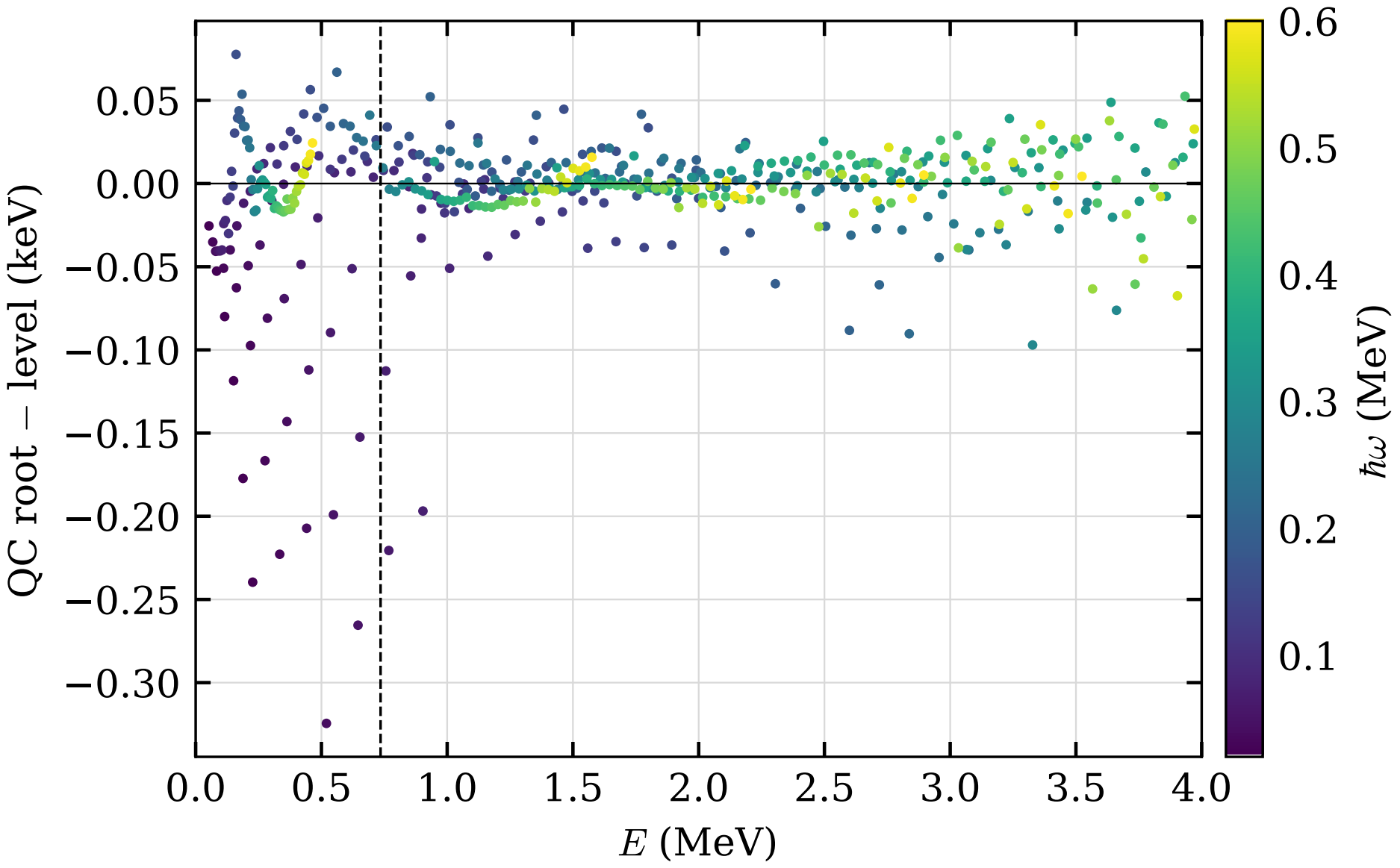


Figure S1: Difference between the quantization-condition (QC) root and the computed energy for each of the 500 fitted levels of the nominal fit, colored by trap frequency. The dashed line marks the $n + {}^{3}\mathrm{He}$ threshold.

with $E_{\mathrm{lo}} = 0.125778$ MeV and $E_{\mathrm{hi}} = 2.47915$ MeV.

These endpoints define the synthetic Chebyshev map, including its continuation outside $[-1, 1]$. We use the production splittings $\Delta(\omega)$ and the free-space intercept of Sec. S1. The cuts $E \leq 3.9$ MeV, $x \leq 6.5$ retain 483–484 levels per synthetic spectrum. The coefficients below are in $\mathrm{fm}^{-1}$ for $a$ and $\mathrm{fm}^{-1}\mathrm{MeV}^{-2}$ for $c$. The columns correspond to the three independent matrix elements of the symmetric matrix $M^0$.

| Coefficient | $(i, j) = (1, 1)$ | $(1, 2)$ | $(2, 2)$ |
| :---: | ---: | ---: | ---: |
| $a_0$ | 0.0458036 | 0.119950 | −0.136147 |
| $a_1$ | 0.0752633 | 0.0544381 | 0.147554 |
| $a_2$ | 0.0270275 | 0.00942530 | −0.0341244 |
| $a_3$ | −0.00368662 | 0.00164736 | 0.00707430 |
| $c_0$ | 0.00801946 | 0.0265080 | −0.118352 |
| $c_1$ | −0.0506035 | −0.0471930 | 0.172568 |

We use the following modifications as stress tests of the extraction, not as a model of EFT truncation errors. We test three modifications, each applied to all independent matrix elements: replacing $\Omega^2$ by $\Omega^2/(1 + \Omega^2/\Omega_c^2)$; adding $\epsilon\sigma_{ij}\widehat{h}(E)$; or applying both. For $E$ expressed numerically in MeV,

$$h(E) = \frac{0.5}{E + 0.5} + \exp[-((E - 1.6)/0.3)^2], \qquad \widehat{h}(E) = \frac{h(E) - 0.411145}{0.319213}.$$

We normalize the function on 400 equally spaced points in $[0.03, 3.9]$ MeV, including endpoints. On this grid, the standard deviations of $M_{ij}^0(E, 0)$ are

$$(\sigma_{11}, \sigma_{12}, \sigma_{22}) = (0.106982,\ 0.0870833,\ 0.119346)\ \mathrm{fm}^{-1}.$$

The unmodified generator lies within the nominal fitting family. The observed noise-free recovery error in $\delta_1$ is $0.06^\circ$ rms, peaking at $0.21^\circ$ just below the neutron threshold. For each modification we

select the noise-free spectrum whose excess residual $d = (R^2 - R_0^2)^{1/2}$ is closest in log space to twice the four-nucleon rms residual (0.0832 keV). Here $R$ is the fitted rms residual and $R_0 = 3.05 \times 10^{-8}$ keV is the unmodified baseline. Even the mildest tested cases exceed the target. The selected cases therefore impose a larger spectral mismatch than the calibration target; the resulting biases are listed below.

| Modification | $\Omega_c$ (MeV) | $\epsilon$ | $d$ (keV) | $\lvert\Delta E_{\text{pole}}\rvert$ | $\lvert\Delta \Gamma_{\text{pole}}\rvert$ | $\lvert\Delta E_{\text{slope}}\rvert$ | $\lvert\Delta \Gamma_{\text{slope}}\rvert$ |
|---|---|---|---|---|---|---|---|
| Trap | 1.6 | 0 | 0.1687 | 1.372 | 1.020 | 1.257 | 1.329 |
| Energy | – | 0.0025 | 0.1260 | 1.253 | 0.948 | 1.066 | 1.419 |
| Both | 1.6 | 0.0025 | 0.1835 | 0.245 | 2.150 | 0.304 | 2.931 |

All parameter biases are in keV.

The synthetic phase biases reach $0.7^\circ$ below 3 MeV and $2.0^\circ$ at 3.9 MeV. The largest bias in $\eta$ is 0.006. We use the same code to continue the reference and fitted matrices to the pole.

## S5. Independent cluster-model test

We use the two-channel cluster model of Teshigawara, Katō, and Filippov [2], with the $^1S_0$ Gaussian parameters listed in Table I of Ref. [3]. We use the finite-size Coulomb potential and 0.763 MeV threshold splitting of Ref. [4]. We compute the levels on the four-nucleon trap grid by Numerov integration to $\max(240\text{ fm}, 9b)$. The levels converge to 0.007 keV and 495 pass the production cuts. The selected order $(7, 1)$ and the four-nucleon order $(6, 1)$ both score 0.006 keV in cross-validation.

Independent continuum matching gives $E_R = 140.98$ keV and $\Gamma = 476.95$ keV at the pole, and 165.0 and 521.5 keV at maximum slope. The trap extraction recovers the pole energy and width to 0.01 and 0.6 keV, and the maximum-slope values to 0.01 and 0.17 keV. Phase errors are at most $0.06^\circ$ through 3 MeV and reach $0.25^\circ$ at 3.9 MeV. The error in $\eta$ is at most $9 \times 10^{-4}$.

## S6. Closed $d + d$ channel

The highest level in the nominal fit (3.971 MeV) lies 23 keV below the free-space $d + d$ threshold. We compare two- and three-channel fits to the same earlier spectra, obtained before the final basis enlargements with cuts $E \leq 4.0$ MeV and $x \leq 5.0$.

We add a charged $d + d$ $^1S_0$ channel to the determinant QC, retaining $(n, m) = (6, 1)$ in the original two-channel block. For the third channel,

$$\mathcal{B}_3 = \frac{g' - Lg}{Lf - f'},$$

where $L$ is the logarithmic derivative at $R = 0.2$ fm of the decaying Coulomb-plus-trap solution, and $f$ and $g$ are the regular and irregular Coulomb solutions, obtained from their series about the origin and analytic in energy.

We clear the denominator $Lf - f'$ when solving the QC. All levels lie below their trapped $d + d$ threshold. We screen for zeros of the isolated-channel denominator $M_{33} - \mathcal{B}_3$ in free space from 1 MeV below the proton threshold to the $d + d$ threshold. Energy-linear couplings introduce spurious poles. Constant new elements also give a zero 0.07 MeV below the proton threshold and a narrow structure in $\delta_1$ near 40 keV. Allowing each new element a constant and an $(\hbar\omega)^2$ term removes these zeros and improves the cross-validation score from 0.095 to 0.089 keV relative to the two-channel fit.

The shifts between the two fits estimate the closed-channel contribution to the uncertainty budget for this catalogue and fitting ansatz. Below the neutron threshold $\delta_1$ shifts by less than $0.1^\circ$. From

that threshold to 3 MeV, the phases shift by at most $0.2^\circ$ and $\eta$ by 0.002. The phases change by up to $1.1^\circ$ at 3.9 MeV. For the pole continuation we approximate the free-space $d + d$ function locally by a polynomial. The pole energy and width shift by 0.06 and 0.07 keV, respectively. Continuing the elastic effective-range function after eliminating both closed channels reproduces these shifts to 0.02 keV. This test probes the $d + d$ threshold structure absent from the synthetic models; it does not establish a general bound on the closed-channel effect.

## S7. Phase shifts and effective-range parameters

Table S2 lists the phase shifts and inelasticity shown in Fig. 2 of the main text.

Extrapolating $X(E)$ to threshold gives $a_C = -41.9(23)$ fm. A three-term fit below 0.2 MeV gives $r_C = 2.9(9)$ fm. Retaining only the constant and $k^2$ terms of this three-term fit places the pole at $E_R = 73.2$ keV, $\Gamma = 90.5$ keV. A separate two-term fit below 0.1 MeV gives $r_C = 2.74$ fm and reproduces the full pole to 0.3 keV in both energy and width.

Table S2: Phase shifts in degrees and inelasticity of the $0^+$ $p + {}^3\mathrm{H}/n + {}^3\mathrm{He}$ scattering matrix, $S_{ii} = \eta e^{2i\delta_i}$. The energy $E$ is in MeV above the $p + {}^3\mathrm{H}$ threshold. The $n + {}^3\mathrm{He}$ channel opens at $E = 0.735$ MeV, between the 0.6 and 0.8 MeV rows; $\delta_1$ follows the continuous branch of $\frac{1}{2} \arg S_{11}$, and $\delta_2$ that of $\frac{1}{2} \arg S_{22}$ starting from zero at the $n + {}^3\mathrm{He}$ threshold. Parentheses denote uncertainties in the last quoted digits, as defined in Sec. S1. For the proton-channel phase shift below 0.2 MeV, see Fig. 2(a) of the main text. The growth of the uncertainties above 3.3 MeV reflects the synthetic floor and the closed $d + d$ channel.

| $E$ | $\delta_1$ | $\delta_2$ | $\eta$ |
| --- | --- | --- | --- |
| 0.2 | 97.5(9) | – | – |
| 0.4 | 102.2(7) | – | – |
| 0.6 | 103.7(3) | – | – |
| 0.8 | 110.2(4) | −20.7(5) | 0.750(7) |
| 1.0 | 105.1(4) | −40.0(3) | 0.568(5) |
| 1.2 | 100.6(3) | −51.0(3) | 0.479(5) |
| 1.4 | 96.6(3) | −59.0(3) | 0.420(5) |
| 1.6 | 92.9(3) | −65.5(3) | 0.376(6) |
| 1.8 | 89.6(3) | −70.8(3) | 0.341(6) |
| 2.0 | 86.5(3) | −75.5(3) | 0.312(6) |
| 2.2 | 83.6(3) | −79.6(3) | 0.287(6) |
| 2.4 | 80.9(3) | −83.2(3) | 0.266(5) |
| 2.6 | 78.4(3) | −86.5(3) | 0.247(4) |
| 2.8 | 76.0(3) | −89.6(4) | 0.230(3) |
| 3.0 | 73.8(3) | −92.3(5) | 0.215(3) |
| 3.2 | 71.6(5) | −94.9(7) | 0.201(3) |
| 3.4 | 69.6(8) | −97.3(10) | 0.188(3) |
| 3.6 | 67.6(18) | −99.6(18) | 0.177(5) |
| 3.8 | 65.8(20) | −101.7(21) | 0.166(7) |

## S8. Sensitivity to the neutron threshold

We repeat the pole continuation on the same sheet with the nominal $M(E, 0)$ fixed, varying only the splitting $\Delta(0)$ in $\kappa_2$. A symmetric difference with step 0.1 keV about the calculated value $\Delta(0) = 0.73514$ MeV gives $\partial E_R/\partial\Delta = 0.41$ and $\partial\Gamma/\partial\Delta = 1.28$ (keV per keV). Increasing the step to 10 keV changes either slope by less than 0.001. For the full shift to the experimental 0.7638 MeV, solving the pole equation gives $E_{\text{pole}} = (84.6 - i\,65.1)$ keV, i.e. shifts of $+11.1$ and $+40.8$ keV in $E_R$ and $\Gamma$. The corresponding average slopes over this interval are 0.39 and 1.42, respectively, reflecting the nonlinear response to the threshold shift. On the real axis the maximum-slope energy and width move by $+12.7$ and $+49.2$ keV, and the energy at which $\delta_1 = 90^\circ$ moves by $+95$ keV, from 0.150 to 0.245 MeV.

The sensitivity can be seen on the real axis at the nominal pole energy, $E = 0.07351$ MeV. Here (for the nominal coefficients) $M_{22} = -0.2046$ fm$^{-1}$ partially cancels $\kappa_2$ in the denominator of $X = M_{11} - M_{12}^2/(M_{22} + \kappa_2)$. At this fixed energy the threshold shift increases $\kappa_2$ from 0.15470 to 0.15801 fm$^{-1}$ and reduces the magnitude of the denominator by 6.6%. The two terms in $X$ also partially cancel, so $X$ rises from 0.0276 to 0.0341 fm$^{-1}$, an increase of 24%.

The extraction budget in Table S1 uses the calculated splitting throughout. The variation above isolates the explicit dependence on $\Delta(0)$ at fixed $M(E, 0)$.


\end{document}